\documentclass[lettersize,journal]{IEEEtran}
\usepackage[T1]{fontenc}
\usepackage{newtxtext}
\usepackage{amsmath}
\usepackage{newtxmath}
\usepackage[nocompress]{cite}
\usepackage{graphicx,booktabs}
\usepackage{microtype}
\usepackage[hidelinks]{hyperref}
\usepackage{pdfpages}
\hypersetup{pdftitle={Rank-Preserving Pruning and the Limits of Aggregate SLOs in Deadline-Constrained Multi-Evidence Retrieval},pdfauthor={Manuscript draft}}
\newtheorem{theorem}{Theorem}

\newtheorem{lemma}[theorem]{Lemma}
\ifdefined\symbf
  
\else
  
\fi
\newcommand{\Ind}[1]{\mathbf{1}\!\left\{#1\right\}}
\newcommand{\pos}[1]{\left[#1\right]_{+}}
\newcommand{\ceil}[1]{\left\lceil #1\right\rceil}
\newcommand{\floor}[1]{\left\lfloor #1\right\rfloor}
\newcommand{\clamp}[3]{\operatorname{clip}_{[#1,#2]}\!\left(#3\right)}
\newcommand{\ms}{\,\mathrm{ms}}
\newcommand{\persec}{\,\mathrm{s}^{-1}}
\newcommand{\offers}{\mathcal{I}}
\newcommand{\neighbors}{\mathcal{N}}
\newcommand{\rejectionPressure}{p_{\mathrm{rej}}}
\newcommand{\held}{N_{\mathrm{pend}}}
\newcommand{\confirmed}{L_{\mathrm{obs}}}
\newcommand{\otherlate}{L_{\mathrm{other}}}
\newcommand{\MetricDisplay}{%
  \begin{equation*}
  G=\frac{N_{\offers}}{\Delta},\qquad
  U_A=\frac{N_A}{P_A},\qquad
  Q_k=\frac{\sum_{i\in\offers}y_i s_i H_{i,k}}
            {\sum_{i\in\offers}y_i s_i}.
  \end{equation*}}

\usepackage{algpseudocode}
\algrenewcommand\algorithmicrequire{\textbf{Input}}
\algrenewcommand\algorithmicensure{\textbf{Output}}
\title{Rank-Preserving Pruning and the Limits of Aggregate SLOs in Deadline-Constrained Multi-Evidence Retrieval}

\author{
\IEEEauthorblockN{
Lin Huang$^{1, 6, 7}$,
Yujuan Tan$^{2}$\IEEEauthorrefmark{1},
Weisheng Li$^{3}$,
Lixiang Zeng$^{4}$,
Kun Yang$^{5}$,
Suihan Xiao$^{7}$}

\IEEEauthorblockA{$^1$Chongqing University. No. 55, University Town South Road, Gaoxin District, Chongqing, 401331, China}\\
\IEEEauthorblockA{$^2$National University of Defense Technology. No.1, Fuyuan Road, Kaifu District, Changsha, Hunan, 410073, China}\\
\IEEEauthorblockA{$^3$Chongqing University of Posts and Telecommunications. No.2, Chongwen Road, Nan’an District, Chongqing, 400065, China}\\
\IEEEauthorblockA{$^4$University of Toronto Mississauga. 3359 Mississauga Road, Mississauga, Ontario, L5L 1C6, Canada.}\\
\IEEEauthorblockA{$^5$Chongqing Huayuan Zhixin Technology Co., Ltd. No.216 Xinhua Road, Jiefangbei Subdistrict, Yuzhong District, Chongqing, 400010‌, China.}\\
\IEEEauthorblockA{$^6$Inspur Yunzhou Industrial Internet Co., Ltd. No.1036 Langchao Road, Lixia District, Jinan, Shandong, 250101, China.}\\
\IEEEauthorblockA{$^7$Guoqi Zhimo (Chongqing) Technology Co., Ltd. 5th Floor, Building B15, Xiantao Data Valley, Yubei District, Chongqing, 401122, China.}\\

\IEEEauthorblockA{\IEEEauthorrefmark{1}Corresponding Author: Yujuan Tan. Email: tanyujuan@gmail.com}\\
\IEEEauthorblockA{Contributing authors: h72001346@163.com, liws@cqupt.edu.cn, lixiangz777@gmail.com, yangkun@huayuanzhihe.com, xiaosuihan@inspur.com}
}

\begin{document}
\maketitle

\begin{abstract}
A retrieval service can meet its latency and rejection targets while delivering no complete evidence to requests that arrive with little time left. We study this failure under a 500-millisecond client deadline. Our service removes redundant candidate transfers and bounds the support that cross-model evidence can contribute to a two-stage ranking. We prove when both operations preserve the ordered output. We then derive sharp bounds on the timely delivery that aggregate service objectives imply for a cohort and use client receipts to audit completed windows. A deadline-aware controller tests whether the displaced requests can still finish under a local service forecast. In paired HTTP replays of 1,200 historical automotive questions, pruning increases timely complete deliveries by 8.25 and 8.53 per second in two controlled experiments. Under a controlled delay affecting four percent of offers, the controller raises timely evidence delivery in that cohort from 37.51 to 95.36 percent relative to a remaining-time gate. A follow-up comparison finds no significant incremental benefit over simpler deadline scheduling with adaptive capacity. A two-hour run further shows how aligned monitoring windows conceal tail violations. These results separate ranking fidelity, admission losses, and the limits of service assurances.
\end{abstract}


\section{Introduction}\label{sec:intro}
\IEEEPARstart{A}{ driver} might ask whether a particular vehicle can tow a trailer and which equipment the maneuver requires. A paragraph on towing capacity alone leaves the second part unanswered. A search service that returns both paragraphs after the client stops waiting also fails the request. The distinction matters in a retrieval-augmented application \cite{rag}, where a downstream component may have a fixed time budget for collecting supporting material. Service operators need to know how often a client actually receives all required evidence within that budget.

Tail latency complicates service-level objectives (SLOs) \cite{tail}. In multi-tenant service chains, latency also enters the assessment of availability \cite{chains}. A further problem arises when the service can decline work. A percentile over successful responses excludes rejected requests. A rejection budget limits their number but allows losses to concentrate on clients that have spent time upstream. Accuracy among successes can then rise while these clients receive less useful evidence.

\begin{figure}[t]
\centering
\includegraphics[width=\columnwidth]{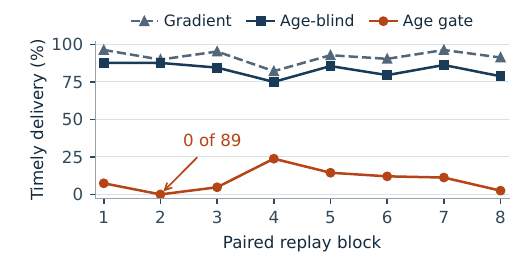}
\caption{Motivating replay. Each point counts timely complete responses among all answerable delayed offers in a block. The remaining-time gate meets both aggregate timing and rejection targets in every block. The gradient and age-blind controls experience the same scheduled delays.}
\label{fig:failure}
\end{figure}

We encountered this failure in an automotive retrieval service. In an early replay, we held back four percent of scheduled requests for 235 ms before HTTP dispatch. The remaining-time gate charged this delay against a 500 ms deadline. In one block it rejected all 96 delayed requests, including all 89 with annotated answers. The block still achieved a 366 ms successful-response 99th percentile (P99), 6.96\% overall rejection and 96.68\% top-10 completeness on answered positives. A controller that ignored elapsed client time delivered complete evidence to 78 of those 89 requests on time. Fig.~\ref{fig:failure} shows the larger pattern across eight blocks. Giving a controller more accurate timing information can make this failure worse if it treats all waiting work as an immutable queue.

The observation raises two linked questions. Can we make room for more work without changing the evidence that a fixed retrieval computation would return? Once capacity becomes available, which requests benefit? A dynamic ranker can trade retrieval quality for speed, and a controller can change the mix of served questions. Comparing only mean latency or accuracy on survivors cannot distinguish these effects.

We study the questions at the boundary between a client and a live retrieval endpoint. Our accounting unit is an offered, answerable request whose client receives all required evidence by its deadline. We make three contributions.

\begin{enumerate}
\item We combine an ordered filter at a process boundary with an upper bound on cross-model support in a two-stage ranker. We prove that both transformations preserve a specified ordered prefix under fixed inputs. Two controlled ablations measure the resulting change in timely complete throughput.
\item We derive the smallest cohort delivery count consistent with aggregate quality, rejection and tail constraints. A second, invertible bound states which local quality and loss counts suffice to protect a cohort. A receipt audit gives a separate certificate for completed windows with outstanding client feedback.
\item We evaluate a controller that reserves capacity according to observed request age and checks the deadlines of jobs displaced by a new arrival. The experiments isolate pruning from scheduling, compare simpler policies and identify violations missed by aligned monitoring. A separate four-policy experiment limits how much of the measured improvement can be attributed to the reservation rule.
\end{enumerate}

Our evaluation concerns a fixed historical workload and an explicitly induced timing disadvantage. It measures paragraph retrieval before generation. It therefore supports claims about service behavior on these replays and leaves open the behavior on new customer populations, distributed clocks and generated answers.

\subsection{Relation to Prior Work}\label{sec:related}
\subsubsection{Retrieving multiple pieces of evidence}
HotpotQA \cite{hot} and MuSiQue \cite{mus} illustrate why a question may need several supporting passages. Joint candidate selection \cite{joint} and beam retrieval \cite{beam} address dependencies between passages. We use an all-groups criterion that admits alternative paragraphs for each requirement. This criterion exposes two additional losses in a live system. A highly ranked evidence set may never reach the client, and a tight list limit may make some requirements impossible to cover. We keep such questions in the workload.

\subsubsection{Avoiding unnecessary computation}
WAND \cite{wand}, block-max indexes \cite{block} and dynamic superblock pruning \cite{super} exploit upper bounds to skip work in sparse retrieval. We use the same general principle after vector search. The bound here applies to an expensive nonnegative transfer term, with a fixed anchor and a second ordering inside the selected set. A separate filter reduces process-to-process traffic while preserving a downstream empty-result branch. Neither operation changes the vector database search depth. Our measured endpoint is the resulting change in useful service after the admission policy reacts.

\subsubsection{Service capacity and overload}
Clipper \cite{clipper} exploits batching, and Clockwork \cite{clockwork} exploits predictable execution times. Latency constraints guide resource placement in IoT applications \cite{tsc} and queueing decisions for serverless functions in Eunomia \cite{eunomia}. Breakwater \cite{breakwater} regulates load with receiver credits. Rajomon \cite{rajomon} coordinates overload control across services. Envoy \cite{envoy} adjusts concurrency using latency feedback. JITServe \cite{jitserve} handles imprecise request information, while SAGE \cite{sage} varies retrieval depth by query. We test local adaptations of the gradient and depth rules on a shared backend. The results apply to these adaptations.

\subsubsection{The unit of protection}
DistServe \cite{distserve} measures per-GPU capacity under first-token and per-token latency constraints. GoodServe \cite{goodserve} schedules mixed workloads to increase SLO-compliant throughput. Fair serving can account for token costs \cite{vtc}. For retrieval we ask which clients receive every required passage on time. This adds a content requirement to the deadline and keeps rejected questions in their original cohorts. Verifying delivery requires client receipts and offline evidence labels.

\section{Service Model and Measurement}\label{sec:model}
\begin{figure*}[t]
\centering
\includegraphics[width=.99\textwidth]{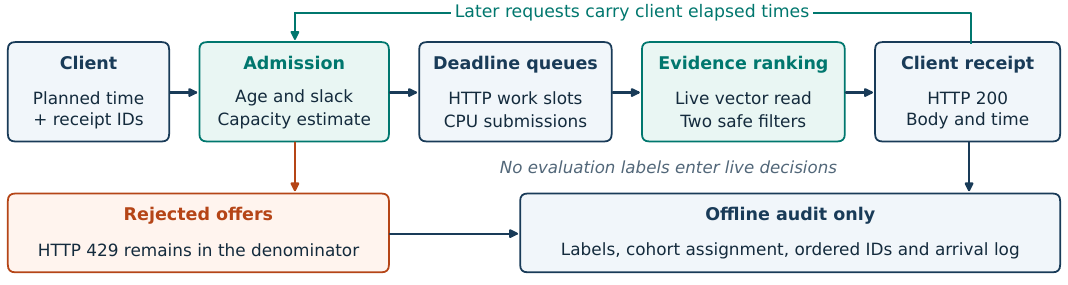}
\caption{Pruned service path and client audit. The gateway sees a planned start time and up to eight recent receipts. At admission, an urgent arrival can change the order of waiting jobs. Inside ranking, the two filters act on records sent to workers and on support rows evaluated by the light ranker. Only the evaluator links reference groups and injected delays to outcomes.}
\label{fig:path}
\end{figure*}

\subsection{What Counts as a Delivery?}
Let $\offers$ index the requests scheduled in an interval. For $i\in\offers$, $a_i$ is the planned issue time and $c_i$ the end of the client read, both in milliseconds. Set $c_i=+\infty$ if no response arrives. Then $T_i=c_i-a_i$ includes pre-dispatch delay, network transit, serialization, queuing and computation. The deadline is $D=500\ms$. Let $s_i,y_i\in\{0,1\}$ indicate a valid HTTP 200 response and an answerable question, respectively. We count HTTP 429 as a rejection and track other errors separately.

For $y_i=1$, let $\mathcal{G}_i$ be a nonempty family of nonempty sets of acceptable paragraph IDs, one set per requirement. Let $\mathcal{L}_{i,k}$ contain the IDs in the first $k$ returned positions, or all IDs if fewer than $k$ are returned. For $k\in\{5,10\}$ and $y_i s_i=1$, define completeness $H_{i,k}$ and timely delivery $X_i$ using the indicator $\Ind{\cdot}$, equal to one for a true condition and zero otherwise.
\begin{align}
 H_{i,k} &= \prod_{g\in\mathcal{G}_i} \Ind{g\cap\mathcal{L}_{i,k}\ne\varnothing},\label{eq:coverage}\\
 X_i &= y_i s_i H_{i,10}\,\Ind{T_i\le D}. \label{eq:deliver}
\end{align}
If $y_i s_i=0$, set $H_{i,k}=X_i=0$ without evaluating the product. Rejected positives remain in the denominator. The 4,096-byte body holds up to ten original passages with distinct IDs. We check vehicle, source, text, boundaries and the pinned first result. KILT \cite{kilt} scores provenance alongside task performance. ALCE \cite{alce} evaluates citations in generated text. Here the audit ends when the retrieved evidence reaches the client.

For any $A\subseteq\offers$, write $P_A=\sum_{i\in A}y_i$ and $N_A=\sum_{i\in A}X_i$. Over $\Delta>0$ scheduled seconds, goodput, cohort delivery and served completeness are respectively \MetricDisplay{} A rate with a zero denominator is unreported. Reporting both $U_A$ and $Q_k$ reveals changes in who is served. With $P=P_{\offers}$, the positive offers partition as
\begin{equation}
 P = N_{\mathrm{unserved}} + N_{\mathrm{incomplete}}
     + N_{\mathrm{late,hit}} + N_{\offers}. \label{eq:ledger}
\end{equation}
The first three terms count unserved, served but incomplete, and complete but late positives. A late, incomplete response enters only the second term.

\subsection{Three Event Orders in a Single Trace}
Fig.~\ref{fig:path} separates the planned order used to score the client, the decision order seen by the server and the order in which receipts arrive. An induced pre-dispatch wait can change the first two orders. A fast later request may report completion before a slower earlier one. The server associates each receipt with its original admission identifier. In the experiment the load generator and the service use the same host monotonic clock. A remote deployment would need a trusted translation from client budget to server time.

We audit contiguous windows of $W=2{,}400$ offers in planned order. Physical compliance requires at most 10\% rejections, zero other errors and a P99 of at most $D$ among successes. Given $R<W$ rejections and no other errors, let $T^{\mathrm{ok}}_{(j)}$ denote the $j$th smallest latency among the $W-R$ successes. With $j_{99}=\ceil{0.99(W-R)}$, the nearest-rank test is
\begin{equation}
 T^{\mathrm{ok}}_{(j_{99})}\le D \quad\Longleftrightarrow\quad L\le\floor{0.01(W-R)}, \label{eq:p99}
\end{equation}
where $L$ counts late successes. Our \emph{joint} audit also requires $Q_{10}\ge 0.96$ and $U_A\ge 0.90$ for the induced-delay cohort when present. This window audit is distinct from the aggregate goodput target and the separate top-5 check. We next show how to save work before asking what these objectives imply for an individual cohort.

\section{Rank-Preserving Work Reduction}\label{sec:pruning}
The controller can reduce load by rejecting a request or assigning a cheaper ranking procedure. Both may alter (\ref{eq:deliver}). We first look for work that cannot affect an already selected procedure. The two transformations below address different costs. One reduces the list serialized to a worker. The other removes rows from a weighted support calculation. Both reuse the original retrieval scores.

\subsection{Filtering Before a Process Boundary}
A vector query returns a list $V$ of points ordered by the backend. Multiple points can refer to one catalog record. A worker resolves each point to a record, checks catalog membership and optional variant compatibility, eliminates repeated records and stops after $K$ usable records, where $K$ is a positive integer. Denote this ordered projection by $\pi_K(V)$. When the downstream path uses only $\pi_K(V)$, its scores and the bit $\Ind{V\ne\varnothing}$, the gateway can compute the projection before serialization.

There is a corner case. A nonempty vector list may contain no usable record. Replacing the list by an empty one can change a downstream fallback. In this case we send a single original ineligible record that the worker will discard. The worker sees a nonempty input and its projected output remains empty. When $\pi_K(V)$ is nonempty the worker simply applies the same idempotent projection. This handles distinctness and ties without re-sorting. The scan takes $\mathcal{O}(|V|)$ expected time with a hash set and $\mathcal{O}(K)$ auxiliary space, and sends at most $K$ records for $K\ge1$. The vector database still executes the original request.

\subsection{A Bound for Two-Stage Evidence Ranking}
For a fixed query the light path anchors the first of at most 32 candidates. For candidate $c$, let $p_c$ be the frozen point logit and $t_c$ its relation score. The bank uses disjoint vehicle models. Let $\neighbors$ index up to 16 nearest neighbors, with cosine similarities $z_j$ and field support $a_{cj}\in[0,1]$. Write $\clamp{\ell}{h}{x}=\min\{h,\max\{\ell,x\}\}$ for $\ell\le h$. For $\neighbors\ne\varnothing$, set $z_\star=\max_{j\in\neighbors}z_j$ and define
\begin{align}
 w_j &= \frac{\exp\!\bigl(18(z_j-z_\star)\bigr)}{\sum_{\ell\in\neighbors}\exp\!\bigl(18(z_\ell-z_\star)\bigr)},\quad j\in\neighbors, \label{eq:weights}\\
 \eta_c &= \gamma\sum_{j\in\neighbors} w_j a_{cj},\qquad
 \gamma=\clamp{0}{1}{\frac{z_\star-0.45}{0.34}}. \label{eq:support}
\end{align}
Subtracting $z_\star$ stabilizes the exponentials without changing the weights. Set $\eta_c=0$ if the signal is absent. The base score is $b_c=p_c+1.55t_c$. The outer score $o_c=b_c+3.35\eta_c$ selects a prefix of length $M$, including the anchor. Within the top ten, the score $p_c+1.25t_c+2.30\eta_c$ determines the top five. The original order is restored within each block. Later processing may use positions beyond ten.

\begin{theorem}[Conditional order preservation]\label{thm:safe}
Fix the input, projection interface, ranking tier and deterministic tie rules. Assume exact arithmetic, a pinned anchor at both cuts, $\neighbors\ne\varnothing$ and a pool of $n_c\ge M\ge10$ candidates. Let $\theta$ be the $(M-1)$st largest nonanchor base score. The gateway projection and setting $\eta_c=0$ for all nonanchors satisfying
\begin{equation}
 b_c + 3.35\max_{j\in\neighbors}a_{cj}<\theta \label{eq:skip}
\end{equation}
preserve the ordered light-path prefix. Zero-support rows and the pinned anchor need no support evaluation.
\end{theorem}
\begin{IEEEproof}
The projection preserves the nonempty bit and the scored subsequence. In (\ref{eq:weights}), $w_j\ge0$ and $\sum_{j\in\neighbors}w_j=1$. As $0\le\gamma\le1$, we have $0\le\eta_c\le\max_{j\in\neighbors}a_{cj}$. At least $M-1$ nonanchors have base scores at least $\theta$ and outer scores no lower than their base scores. A row satisfying (\ref{eq:skip}) lies strictly below all these rows. Zeroing all such bonuses thus preserves the prefix and every nonanchor score used at the inner cut. The anchor is fixed and the final order is deterministic.
\end{IEEEproof}

The strict inequality is necessary. For example, with one contested slot, a candidate with a base score of 0.8 and a possible increment of 0.2 could tie a candidate at 1.0 and win on the original order. Using an inner threshold alone is also unsafe because the outer cut decides which rows enter the inner comparison.

\subsection{Implementation and Limits}
The implementation evaluates nonanchor rows with nonzero support whenever the upper bound in (\ref{eq:skip}) is at least $\theta-10^{-5}$. Invalid ranges or prefix sizes trigger the full computation. If adjacent nonanchor scores in either sorted list differ by at most $10^{-9}$ and either bonus is nonzero, we recompute the dense scores. We also check ordered digests, since changing the matrix shape can change floating-point reductions.

The support maximum still scans the support entries. For $n_c$ candidates, $|\neighbors|$ neighbors and $n_e$ retained rows, the bound scan costs $\mathcal{O}(n_c|\neighbors|)$ and the weighted operation processes $n_e|\neighbors|$ entries. The benefit depends on data layout, transfer cost and the ranking implementation. A lower row count does not imply an equal fractional saving in processor time. The theorem applies within a tier. When a shorter queue makes the expensive tier available, or changes who gains admission, a paired service experiment is needed to measure the total effect.

\section{What Can an Aggregate SLO Certify?}\label{sec:bounds}
More completions increase the opportunity to serve a disadvantaged cohort. The allocation of those completions remains unknown. We derive worst-case counts using only the information in an audit. The bounds are sharp over binary service outcomes consistent with the stated counts. Additional information such as impossible evidence sets can restrict that class.

\subsection{A Blind Spot in Aggregate Objectives}
Consider a window of $W$ offers containing $P$ positives. Assume integer counts $0\le R\le B<P\le W$, where $B$ is the rejection budget, with no other errors. Given $q\in[0,1]$ and $\alpha\in[0,1)$, require $Q_{10}\ge q$ and $L\le\floor{\alpha(W-R)}$. Write $\pos{x}=\max\{0,x\}$.

\begin{theorem}[Cohort floor from aggregate objectives]\label{thm:global}
Fix a cohort $A$ with $m=P_A$ positives. Define the smallest aggregate count compatible with the objectives by
\begin{equation}
 K_\star = \pos{\min_{r\in\{0,\ldots,B\}}\!\bigl\{
 \ceil{q(P-r)}-\floor{\alpha(W-r)}\bigr\}}.
 \label{eq:global}
\end{equation}
The sharp cohort minimum over these same outcomes is
\begin{equation}
 N_A^{\min}=\pos{K_\star-(P-m)}. \label{eq:floor}
\end{equation}
\end{theorem}
\begin{IEEEproof}
At a fixed $R=r$, at least $P-r$ positives receive responses. At least $\ceil{q(P-r)}$ of these are complete. Lateness can consume at most $\floor{\alpha(W-r)}$ complete responses. This gives (\ref{eq:global}), of which at most $P-m$ can lie outside the cohort. To attain the bound, choose a minimizing $r$, place all rejections on positives and make exactly the required number of served positives complete. Assign as much allowed lateness as necessary to those complete responses. Permute the positive outcomes so that timely completions fill the complement of the cohort first. This preserves every aggregate count and attains (\ref{eq:floor}).
\end{IEEEproof}

For our aligned blocks, $W=2{,}400$, $P=2{,}110$, $B=240$, $\alpha=0.01$ and $q=0.96$. Equation~(\ref{eq:global}) gives $K_\star=1{,}775$. A cohort containing up to 335 positives can receive zero timely complete responses. Even $q=1$ leaves 261 positives unprotected. The entire induced cohort of 96 offers fits inside either allowance. This explains why a service operator cannot infer cohort protection from the three aggregate thresholds, even under perfect ranking of successful requests.

\subsection{An Invertible Local Condition}
In cohort $A$, let $m=P_A>0$, $d$ be the number unserved and $\ell$ the number of late successes. Both losses include unanswerable offers. Let $S_A$ and $F_A$ count served positives and those complete at ten, respectively. Assume $F_A\ge q_A S_A$ with $q_A\in[0,1]$. This count inequality stays defined for $S_A=0$.
\begin{theorem}[Local certificate and its inverse]\label{thm:local}
For $0<\tau\le1$, put $a_A=\pos{m-d}$ and $b_A=\ceil{\tau m}+\ell$. The sharp lower bound is
\begin{equation}
 N_A\ge\pos{\ceil{q_A a_A}-\ell}. \label{eq:local}
\end{equation}
The counts and the quality premise alone imply $U_A\ge\tau$ if and only if
\begin{equation}
 a_A\ge b_A \quad\text{and}\quad q_A a_A>b_A-1. \label{eq:inverse}
\end{equation}
\end{theorem}
\begin{IEEEproof}
At least $a_A$ positives are served, of which at least $\ceil{q_A a_A}$ are complete. To attain (\ref{eq:local}), assign unserved outcomes to positives first, attain the rounded minimum for completeness and spend late responses on complete positives first. Any remaining lateness fits among other successes. The target requires $\ceil{q_A a_A}\ge b_A$. Since $b_A$ is integral, this is equivalent to $q_A a_A>b_A-1$. As $q_A\le1$, it forces $a_A\ge b_A\ge1$. Only then may we divide to obtain $q_A>\frac{b_A-1}{a_A}$.
\end{IEEEproof}

For example, with $m=89$, $d=5$ and $\ell=0$, a local quality floor of 96\% implies at least 81 timely complete responses and suffices for 90\% delivery. With $d=9$ there can be only 80 served positives in the worst case, fewer than the 81 needed. The counts identify when additional ranking work alone cannot provide the desired assurance. We do not substitute a global quality estimate for $q_A$. The server has no live answerability labels, and our local certificate is retrospective.

\subsection{Receipts and Unresolved Successes}\label{sec:receipt}
Li et al. \cite{cloudedge} use delayed feedback to update a cloud--edge scheduler asynchronously. In our audit the question is what a closed window certifies before all receipts arrive. In a server-order window with $R<W$ rejections and no other errors, let $\confirmed$ count confirmed late successes and $\held$ count successes with unresolved client latency. If all unresolved responses may be late simultaneously, the P99 target is certified for every completion of the missing feedback if and only if
\begin{equation}
 \confirmed+\held\le\floor{0.01(W-R)}. \label{eq:ack}
\end{equation}
The worst completion declares every unresolved receipt late. Conversely, if (\ref{eq:ack}) fails, this completion witnesses insufficiency. Failure to certify is therefore distinct from an observed violation. The same substitution gives a conservative $\ell$ for (\ref{eq:local}) when the corresponding cohort counts are available.

In the motivating replay, only 508 of 16,801 server windows for the age gate were certifiable at closure. After 64 and 128 further decisions, the counts rose to 16,019 and 16,743, respectively. All 16,801 client windows met the physical objectives, yet 3,825 had no timely complete delivery to a delayed positive. Feedback improved knowledge of the aggregate tail without resolving the allocation problem. A server certificate must also stay attached to the order it covers. Reordering requests into planned client time changes the window membership.

\section{Admission with Remaining Deadlines}\label{sec:control}
A gate that adds an arriving request's age to the cost of all in-flight work can reject a request that would meet its deadline if placed before sufficiently slack jobs. We investigate whether a small capacity reserve and a check of the displaced jobs can reduce this concentration of loss. The analytical results in Section~\ref{sec:bounds} motivate measuring that outcome. They supply no oracle to the controller.

\subsection{From a Scalar Gate to an Insertion Test}
At time $t$ (ms), let $n$ be the number of in-flight jobs and $\widehat{\mu}$ the estimated rate in completions per second. Set $\delta=\frac{1000}{\max\{1,\widehat{\mu}\}}\ms$. For planned start $a_i$, the gateway uses age $e=\clamp{0}{2D}{t-a_i}$ and deadline $t+D-e$. The scalar gate charges $(n+1)\delta$ plus age and a margin. Our controller counts $h$ jobs from other policies ahead of its own $n-h$ jobs. Insert the arrival after equal deadlines at position $r$ (one-based). Let $d^{\prime}_j$ be the new ordered deadlines and $\beta$ the residual buffer. The minimum affected slack is
\begin{equation}
 \sigma_r=\min_{r\le j\le n-h+1}\!\bigl\{d^{\prime}_j-t-\beta-(h+j)\delta\bigr\}. \label{eq:slack}
\end{equation}

\begin{lemma}[Local feasibility]\label{lem:slack}
For integer positions $1\le r\le n-h+1$, fix the forecast and assume every position before $r$ is feasible. The updated sequence meets every predicted deadline if and only if $\sigma_r\ge0$.
\end{lemma}
\begin{IEEEproof}
Positions before $r$ are unchanged. Position $r$ is new and every later position moves back by one completion. The slack of exactly those positions appears in (\ref{eq:slack}). For equal serial service increments and available jobs, exchanging an adjacent deadline inversion cannot increase maximum lateness. The earlier deadline gets an earlier finish, and the later deadline inherits the former finish of the earlier deadline. Repeated exchanges yield deadline order.
\end{IEEEproof}

For example, consider three jobs with 160, 180 and 200 ms remaining. At $\delta=30\ms$, $\beta=20\ms$ and $h=0$, an arrival with 90 ms remaining fails the 140 ms tail forecast. Placing it first costs 50 ms for its own completion and leaves 80, 110 and 140 ms forecast completion times for the displaced jobs. All four deadlines are feasible in this model. The live service has variable costs, multiple workers and nonpreemptive work. These departures from the model are measured at the client.

\subsection{Adaptive Capacity and Urgent Offers}
An arrival is urgent if $e\ge \frac{D}{4}$. The injection flag is hidden. The urgency average $\rho$ uses gain 0.01. Write $\rejectionPressure=\min\!\left\{1,\frac{R_{\mathrm{hist}}}{240}\right\}$, where $R_{\mathrm{hist}}$ counts rejections still in the 2,400-decision window after expiry. Let $v=\min\!\left\{1,\frac{B_{\mathrm{urg}}}{3}\right\}$, where $B_{\mathrm{urg}}$ counts known denials and confirmed late responses in the most recent 100 urgent positions, attributed by offer order. Let $J$ be a smoothed high quantile of ordinary client latency minus age and predicted work. The buffer $b$, capacity $C$ and reserve $u$ are
\begin{align}
 b&=\max\{0.30D,J+(0.34-0.075\,\rejectionPressure)D\},\label{eq:buffer}\\
 C&=\clamp{24}{128}{\floor{\frac{D-b}{\delta}}},\label{eq:capacity}\\
 u&=\min\!\left\{\floor{\frac{C}{4}},\ceil{\min\{32,C\}\,\rho(1+v)}\right\}.
 \label{eq:reserve}
\end{align}
As rejections accumulate, the ordinary buffer shrinks to admit more work. Urgent losses increase the reserved share, which cannot exceed a quarter of estimated capacity. The constants are engineering settings fixed for the main comparison. We set $\beta=J+0.07D$ in the insertion check.

\begin{figure}[t]
\centering
\begin{minipage}{.98\columnwidth}
\ifdefined\EditableAlgorithm\small\hrule\smallskip
\begin{algorithmic}[1]
\Require Offer $i$, time budget $D$, queue state and receipts
\Ensure Admit or reject $i$ and update the controller state
\State Process receipts and expire old losses and permits.
\State Update $e,\rho,v,\delta,b,C,u,\beta$ and the live permit count $Z$.
\State Reject if $n\ge128$. Find insertion rank $r$ otherwise.
\If{$e<\frac{D}{4}$}
  \State Reject if $n\ge C-u$ or $e+(n+1)\delta+b>D$.
  \State If $r\le n-h$, reject when $\sigma_r<0$.
\Else
  \State Compute $\sigma_r$ by (\ref{eq:slack}).
  \If{$\sigma_r<0$ or $n\ge C+\max\{2,u\}$}
    \State Reject if $v<1$ or $Z\ge12$.
    \State Reject if $\sigma_r<-0.08D$ or $n\ge C+u$.
    \State Record a permit at this decision index.
  \EndIf
\EndIf
\State Insert $i$ by deadline, store its metadata and \textbf{admit}.
\end{algorithmic}
\smallskip\hrule\else\includegraphics[width=\linewidth]{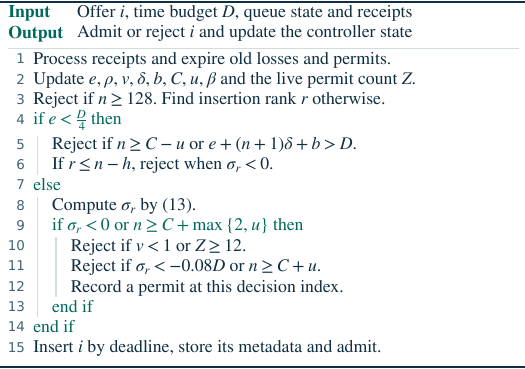}\fi
\end{minipage}
\caption{Deadline-aware insertion at the gateway. Each rejection records a loss and terminates the procedure. The ordinary branch checks (\ref{eq:slack}) only if insertion displaces a job. The urgent branch may spend one permit per arrival.}
\label{fig:algorithm}
\end{figure}

Fig.~\ref{fig:algorithm} shows the insertion controller. Ordinary arrivals leave $u$ slots in reserve. Urgent arrivals can use that space. Only urgent requests with $v=1$ may spend a permit to cover a predicted shortfall of up to $40\ms$. Insertion, suffix checks and removal cost $\mathcal{O}(n)$ in a sorted array of at most 128 jobs. Both waiting queues use earliest deadline first (EDF). Running database calls and computations are nonpreemptive.

\subsection{Which Part of the Tail Is Controlled?}
Expiring permits before each decision and issuing one only if $Z<12$ caps the permit count $Z$ at 12 in any 2,400 consecutive decisions of one policy. Let $\otherlate$ count late successes without permits. With $R<W$ and no other errors, the following suffices for (\ref{eq:p99}) in decision order.
\begin{equation}
 \otherlate + Z\le\floor{0.01(W-R)},\quad W=2{,}400. \label{eq:risk}
\end{equation}
Each permit adds at most one late response. For $R\le240$ and $Z\le12$, the budget allows at least nine other late responses. Only $Z$ is controlled. Forecast errors and changes in request order can affect the client tail, so we audit both rolling and aligned client windows.

\section{Experimental Design}\label{sec:design}
We ask four questions. (1) Does pruning increase goodput under an unchanged controller? (2) Does deadline-aware admission restore delivery to delayed clients without sacrificing other clients? (3) Which effects remain with a simpler EDF controller? (4) What fails under changes in load and monitoring horizon?

\subsection{Workload and Deployment}
The test collection comprises 1,200 historical customer questions, 100 per vehicle model across 12 models. Of these, 1,055 have complete answer references. There are 549 single-group and 506 multiple-group questions. We preserve the 145 other offers as service load and exclude them from answerable denominators. Multiple groups indicate several evidence requirements and need not imply a chain of reasoning. The question set and annotations predate this study and have been reused during development. We measure repeated service outcomes, with no claim of a fresh customer test set.

The client, HTTP service, Redis metadata and local Qdrant vector store run on one Windows host with an Intel Core i9-11900K processor and 16 logical processors. The service normally uses four ranking processes. Queries use frozen embeddings and real reads against the same read-only collections. We disable result caching, duplicate-request coalescing, online learning, external knowledge acquisition and answer generation. In the main experiment, the FastAPI service uses the same HTTP and database decoding path for every policy. The load generator has a 210-connection limit. The service admits at most 128 in-flight requests, with 32 active service slots and a worker submission limit of twice the process count.

We use an open-loop schedule \cite{open} of 300 requests per second. Each eight-second block contains two separately shuffled passes through the collection, yielding 2,400 offers, 2,110 positives and 1,012 multiple-group positives. The scheduled duration, including time during which a client is waiting to dispatch, defines exposure. The same round shares the question order, relative times and induced positions across policies. We interleave policies in balanced order, maintaining separate controller histories and allowing outstanding work to cross block boundaries. We start a new service for each scenario and exclude warm-up traffic. Blocks within a policy are concatenated in their scheduled order for sliding audits. In the single-policy endurance run, blocks are contiguous in wall time as well.

\subsection{Three Stages and the Policies Compared}
The pruning trial runs ten policies for 20 paired rounds without injected delays. Its key control disables both filters while holding the controller and tier rule fixed. A light-only unpruned run at 40 requests per second supplies reference ordered-ID digests. The delay diagnostic adds receipt feedback and a remaining-time gate, with fixed positions for induced delays. Fig.~\ref{fig:failure} is specific to that study. We use its failure to motivate a later comparison, keeping the two sets of measurements separate.

The primary scenario of the service evaluation rotates the position of one delayed offer in every 25 across rounds. The client waits an additional 235 ms for that offer. Each of eight policies receives 16 blocks, or 38,400 requests. Table~\ref{tab:policies} defines the policies. The first four form a $2\times2$ comparison of two admission and queueing designs with the same two pruning switches. They share a tier rule that allows more extensive evidence processing under spare capacity. Queue changes may affect the realized tier. The gradient and retrieval-depth controls share the backend and run within the same application. We retain a fixed-capacity EDF policy to test the cost of a simpler design.

\begin{table}[t]
\caption{Policy key. Full means both filters are disabled. All other rows use both filters. The last three rows occur only in additional experiments.}
\label{tab:policies}
\centering\footnotesize
\begin{tabular}{@{}clll@{}}
\toprule
ID & Admission & Waiting order & Ranking \\
\midrule
A & Remaining-time gate & FIFO & Full\\
B & Remaining-time gate & FIFO & Pruned\\
C & Insertion controller & EDF & Full\\
D & Insertion controller & EDF & Pruned\\
R & Age-blind rolling gate & FIFO & Pruned\\
E & Envoy-style gradient & FIFO & Pruned\\
S & Remaining-time gate & FIFO & Depth policy\\
F & Fixed limit of 64 & EDF & Pruned\\
\midrule
H & Pooled capacity $C$ & FIFO & Pruned\\
J & Pooled capacity $C$ & EDF & Pruned\\
K & Fixed limit of 64 & FIFO & Pruned\\
\bottomrule
\end{tabular}
\end{table}

The seven planned scenarios include 3,004,800 measured offers. We exclude two development pilots totaling 9,600 offers. We froze the protocol and input hashes locally after those pilots. The scenarios include a no-delay baseline, bursty arrivals, a fifth process, 400 requests per second, the earlier HTTP parsing path and a continuous two-hour run. After examining the primary results we separately specified a four-policy experiment with a new order and 153,600 additional offers. It compares D, F, J and K over 16 rounds. The service evaluation totals 3,158,400 offers, excluding the pruning trial and delay diagnostic. The supplementary material gives exposure by scenario, control settings and all paired comparisons.

\subsection{Endpoints and Inference}
The main targets for D are $G\ge245\persec$, delayed $U_A\ge0.90$, served $Q_5\ge0.84$ and $Q_{10}\ge0.96$. Each block must satisfy the physical objectives. We also check whether overall and multiple-group served completeness at both cutoffs fall within 0.25 percentage points below R. These are descriptive thresholds. We do not treat them as formal noninferiority tests.

For inference we average paired block differences with equal weight. We enumerate all sign flips of the differences for a two-sided test \cite{ir} and adjust the family using Holm's procedure \cite{holm}. The primary family has two outcomes ($G$ and delayed $U_A$) and ten contrasts per outcome. They are D against each other policy, B minus A, C minus A and the interaction $\Delta_{\mathrm{int}}=(Y_{\mathrm{D}}-Y_{\mathrm{C}})-(Y_{\mathrm{B}}-Y_{\mathrm{A}})$, where $Y_a$ is the block outcome under policy $a$. We require significant positive goodput effects against \emph{both} E and S for a superiority claim over those adaptations. The early pruning experiment adjusts nine contrasts. The later mechanism experiment adjusts six tests separately. We apply the bootstrap \cite{efron} to paired block differences, using 10,000 resamples for each individual 95\% interval. The intervals have no simultaneous coverage claim.

The sign-flip interpretation requires exchangeability of the paired differences under sign reversal. Carryover and slow host variation may violate that assumption. We therefore repeat the primary analysis after merging adjacent rounds in pairs. A pooled percentage gives each request equal weight and can differ from the equally weighted block estimate. We never use individual requests or overlapping windows as independent replications.

\section{Results}\label{sec:results}

\begin{table*}[t]
\caption{Primary comparison at 300 requests per second. Each policy receives 33,760 answerable offers, including 1,357 delayed positives. Delivery rates use all offered positives in each cohort. $Q_{10}$ uses served positives. Physical counts are aligned blocks passing both service constraints with zero other errors. Joint and worst refer to 36,001 rolling windows per policy.}
\label{tab:main}
\centering\footnotesize
\begin{tabular*}{\textwidth}{@{\extracolsep{\fill}}lrrrrrrrrr@{}}
\toprule
&Goodput&\multicolumn{2}{c}{Timely delivery (\%)}&Served $Q_{10}$ & P99 & Rejected & Physical & Joint & Worst delayed \\
\cmidrule(lr){3-4}
Policy & ($\mathrm{s}^{-1}$)&Delayed&Ordinary&(\%)&(ms)&(\%)& (of 16)&(\%)&delivery (\%)\\
\midrule
A \quad Gate, full &233.88&8.33&92.04&96.71&363.48&8.24&14&0.00&0.00\\
B \quad Gate, pruned &240.04&37.51&93.25&96.71&357.61&5.84&14&0.00&0.00\\
C \quad Insertion, full &239.63&92.85&90.77&96.68&386.80&5.85&13&76.87&77.38\\
D \quad Insertion, pruned &248.16&\textbf{95.36}&94.04&96.69&339.42&2.73&15&\textbf{93.17}&\textbf{88.37}\\
\midrule
R \quad Age-blind &246.38&87.47&93.66&96.68&428.17&3.16&15&47.69&50.62\\
E \quad Gradient &243.02&89.17&92.26&96.69&373.65&4.50&14&56.56&76.14\\
S \quad Depth policy &243.09&21.59&\textbf{95.12}&96.71&328.31&4.68&15&0.00&0.00\\
F \quad Fixed EDF &\textbf{250.40}&93.52&95.00&96.69&324.23&1.74&16&87.79&77.50\\
\bottomrule
\end{tabular*}
\end{table*}

\subsection{Does Pruning Turn Saved Work into Deliveries?}
In the pruning trial, enabling both filters reduces records sent to workers by 50.95\% and skips 30.65\% of support rows. We find zero ordered-ID digest differences in 45,611 comparable light responses against the low-load reference. On 36,951 positives served by both variants, no question changes its top-10 completeness label. These are separate tests. The former checks rank fidelity at a fixed tier, while the latter includes service decisions and compares only shared successes.

Goodput rises from 234.31 to 242.56 requests per second, a 3.52\% increase. The paired difference is $+8.25$ requests per second (95\% interval $[4.06,11.97]$, adjusted $p=0.00634$), positive in 17 of 20 rounds. Table~\ref{tab:ledger} shows where the extra deliveries came from. The filtered service rejects 1,342 fewer positives and loses 17 fewer complete responses to lateness. The enlarged served set also contains 39 more incomplete responses. The net gain of 1,320 over 160 scheduled seconds recovers the paired estimate exactly.

\begin{table}[t]
\caption{Mutually exclusive positive outcomes from (\ref{eq:ledger}). The two studies differ in load shape and controller. Within each pair, only the pruning switches change.}
\label{tab:ledger}
\centering\footnotesize
\begin{tabular}{@{}lrrrr@{}}
\toprule
&\multicolumn{2}{c}{Pruning trial}&\multicolumn{2}{c}{Primary scenario}\\
\cmidrule(lr){2-3}\cmidrule(l){4-5}
Positive outcome & Off & On & Off (C) & On (D)\\
\midrule
Unserved & 3,388 & 2,046 & 1,984 & 905\\
Incomplete & 1,303 & 1,342 & 1,054 & 1,086\\
Complete but late & 19 & 2 & 49 & 4\\
Timely complete & 37,490 & 38,810 & 30,673 & 31,765\\
\midrule
All positives & 42,200 & 42,200 & 33,760 & 33,760\\
\bottomrule
\end{tabular}
\end{table}

The primary comparison repeats the intervention with the insertion controller and delayed arrivals (Table~\ref{tab:main}). D gains 1,092 timely deliveries over C in 128 seconds, or $+8.53$ requests per second ($+3.56\%$, interval $[3.51,14.74]$, adjusted $p=0.02563$). The gain occurs in 14 of 16 paired rounds. Of 7,472,986 raw records, 3,666,300 cross the process boundary. The bound skips 356,267 of 1,163,424 support rows. Ordered digests agree for all 37,044 comparable light responses, including 15,609 multiple-group responses. The experiments estimate the combined effect of the two filters. They do not identify their individual contributions.

\begin{figure*}[t]
\centering
\includegraphics[width=.986\textwidth]{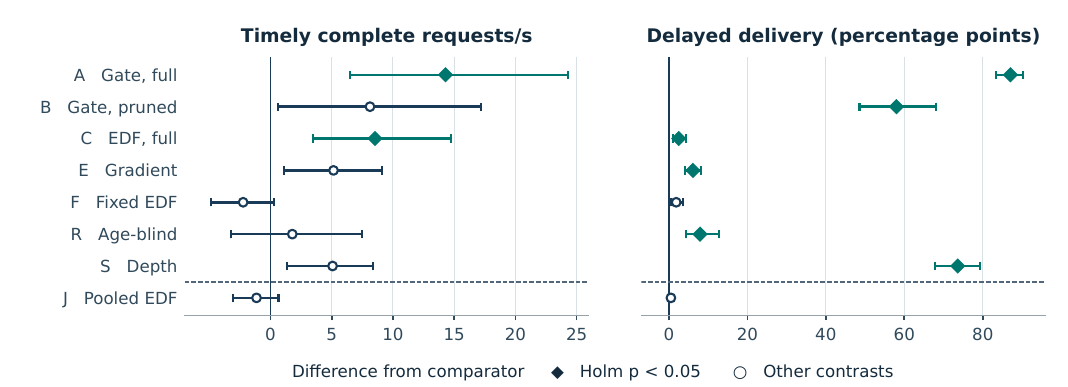}
\caption{Paired differences for D minus the indicated policy. Bars are individual 95\% paired block bootstrap intervals. Diamonds denote significance after Holm adjustment in the corresponding family. The comparison against J below the dashed line comes from the separate follow-up. Full refers to unpruned computation. Each cohort effect is an equally weighted mean of block differences.}
\label{fig:effects}
\end{figure*}

\subsection{Who Receives the Additional Evidence?}
For B and D, served $Q_{10}$ differs by only 0.02 percentage points. Delayed delivery changes from $\frac{509}{1{,}357}$ (37.51\%) to $\frac{1{,}294}{1{,}357}$ (95.36\%). B loses 823 delayed positives to rejection, 23 to incomplete evidence and two to lateness after a complete response. D loses 14, 49 and zero, respectively. The reduction in rejected positives explains the improvement despite the increase in incomplete responses. D also delivers 255 more ordinary positives than B, raising their rate from 93.25\% to 94.04\%.

The equal-block effect on delayed delivery is $+58.00$ percentage points (interval $[48.58,68.08]$, adjusted $p=0.00061$). As Fig.~\ref{fig:effects} shows, D also improves delayed delivery over R by 7.94 points, over E by 6.13 points and over S by 73.63 points (adjusted $p=0.00098$, $0.00183$ and $0.00061$). Absolute goodput differences against E and S are $+5.15$ and $+5.07$ requests per second, with adjusted $p=0.20145$ and $0.14941$. The planned criterion for superiority in goodput fails.

The urgent flag is an observable proxy for lost time. Among 1,536 deliberately delayed offers, D serves 1,522. All 1,522 served delayed requests are marked urgent, as are 185 ordinary successes. The mean reserve among successful requests is 2.35 slots. Only two exceptional admissions occur, and neither is late. D invokes the deeper tier 306 times, compared with 153 for C. The pair therefore illustrates both the value and the limit of Theorem~\ref{thm:safe}. Identical light computations can coexist with different service decisions.

The gate and the controller respond differently to pruning. For delayed delivery the interaction is $-26.51$ points (adjusted $p=0.00357$). The gate gains 29.03 points from pruning, compared with 2.52 for the insertion controller, whose unpruned rate is already near the ceiling. The goodput interaction is $+2.37$ requests per second (adjusted $p=1$). Adding the two main effects as independent gains would misstate the observed behavior.

\subsection{Auditing the Quality and Window Targets}
D serves 32,855 positives and delivers 31,765 on time with complete evidence, or 94.09\% of all offered positives. Served $Q_5$ and $Q_{10}$ are 87.16\% and 96.69\%. For the multiple-group subset they are 74.99\% and 93.90\%, with 115.47 timely complete responses per second. All four descriptive checks relative to R pass.

Table~\ref{tab:complexity} gives an additional analysis by number of required groups. Within each question the annotated groups are pairwise disjoint. A list of $k$ distinct paragraphs can cover at most $k$ such groups. Hence 59 of 1,055 positives cannot achieve complete coverage at five and six cannot achieve it at ten, even with an ideal order. The corresponding ceilings on one complete pass through all positives are 94.41\% and 99.43\%. The served mix can have different ceilings. We retain every question and do not renormalize the scores. The drop from 99.27\% to 81.18\% at ten between single-group and six-to-ten-group questions shows why the overall result is a poor proxy for complex queries.

\begin{table}[t]
\caption{Post hoc stratification for D. $N$ counts distinct questions. Completeness uses served positives. Delivery uses all offered positives in that row. All rates are percentages.}
\label{tab:complexity}
\centering\footnotesize
\begin{tabular}{@{}lrrrrr@{}}
\toprule
Groups & $N$ & Served & $Q_5$ & $Q_{10}$ & Delivery\\
\midrule
1 &549&17,112&98.35&99.27&96.68\\
2 &221&6,880&92.17&98.62&95.94\\
3--5 &226&7,037&77.66&94.70&92.12\\
6--10 &53&1,642&0.00&81.18&78.60\\
11 or more &6&184&0.00&0.00&0.00\\
\midrule
All &1,055&32,855&87.16&96.69&94.09\\
\bottomrule
\end{tabular}
\end{table}

D clears 90\% delayed delivery in all 16 aligned blocks, with a minimum of 90.24\%. It fails the physical requirement in block 11, with a rejection rate of $\frac{270}{2{,}400}=11.25\%$ despite a P99 of 404.92 ms. In 36,001 overlapping windows, 34,680 meet the physical requirements and 33,543 pass the joint audit. The worst delayed rate is 88.37\%. B has 2,139 physically compliant windows with zero timely complete deliveries to delayed positives. D has none.

A retrospective application of Theorem~\ref{thm:local} exposes the cost of certification. With a candidate local quality premise of 96\%, only 22,403 windows satisfy the premise. Of those, 21,156 certify 90\% delivery, all correctly. Actual delivery reaches 90\% in 34,754 windows. The difference of 13,598 windows records the conservatism of using a fixed quality floor and partial counts instead of observing the joint outcomes. The 96\% local premise is an additional analysis. The prespecified quality threshold applies to the overall served population.

\subsection{How Much Does the Reserve Itself Contribute?}
The fixed EDF control F has the highest pooled goodput in Table~\ref{tab:main}. Relative to F, D delivers 25 more delayed positives and 311 fewer ordinary positives. D has a better worst rolling delayed rate (88.37\% versus 77.50\%), though neither the delayed difference of $+1.86$ points nor the goodput difference of $-2.23$ requests per second passes adjustment. F satisfies the physical targets in all 16 blocks. A pure throughput objective would favor F on this trace.

The separately planned follow-up tests a simpler explanation. With fixed capacity, replacing FIFO (K) by EDF (F) increases delayed delivery by 2.95 points (adjusted $p=0.47754$). With adaptive capacity and EDF, adding the urgent admission rules (D versus J) changes delayed delivery by $+0.51$ points (interval $[-0.29,1.34]$) and goodput by $-1.14$ requests per second (interval $[-3.03,0.66]$). Both adjusted $p$-values equal one. J delivers 253.07 requests per second compared with 251.93 for D, and both pass every joint window in this follow-up. These results leave the incremental value of the reserve, suffix check and permits unresolved. The large D versus B contrast estimates a change to the whole admission and waiting policy.

\begin{table}[t]
\caption{Separate follow-up. Each policy receives 1,343 delayed positives. The middle four columns partition these offers. Late counts only complete responses received after the deadline.}
\label{tab:mechanism}
\centering\footnotesize
\setlength{\tabcolsep}{4pt}
\begin{tabular}{@{}lrrrrr@{}}
\toprule
Policy & Rejected & Incomplete & Late & Timely & $G$ ($\mathrm{s}^{-1}$)\\
\midrule
K \quad Fixed FIFO &21&37&49&1,236&251.30\\
F \quad Fixed EDF &31&36&1&1,275&250.58\\
J \quad Pooled EDF &11&37&1&1,294&253.07\\
D \quad Insertion &5&37&0&1,301&251.93\\
\bottomrule
\end{tabular}
\end{table}

Table~\ref{tab:mechanism} shows why an aggregate comparison can miss the mechanism. At fixed capacity, EDF trades ten more rejected delayed positives for 48 fewer complete but late responses and one fewer incomplete response. Once adaptive capacity and EDF are both present, J already loses only one complete response to the deadline in this cohort. D has little remaining room to recover late completions. No exceptional permits were used by D in the follow-up.

The main significance results are sensitive to temporal aggregation. Merging adjacent rounds leaves eight pairs. Even the smallest attainable two-sided sign-flip value, $2^{1-8}=0.0078125$, exceeds the first Holm threshold $\frac{0.05}{20}=0.0025$. No primary comparison survives this sensitivity analysis. The coarser test has limited resolution and cannot establish absence of an effect. The uncertainty warrants particular caution when extrapolating small differences among EDF policies.

\subsection{Changes in Load and Service Capacity}
Table~\ref{tab:stress} reports D across the planned scenarios. With no induced delay, F achieves 250.45 deliveries per second against 247.56 for D. Under bursty arrivals, two consecutive offers in each group of 25 incur delays cycling through 160, 240 and 300 ms. D delivers 97.03\%, 94.82\% and 93.33\% of the positives in these strata, respectively. Its aggregate delayed rate stays above 95\%, while the ordinary rate falls to 91.56\%. A fifth worker yields full joint compliance in eight blocks. Restoring the earlier parsing path reduces observed goodput to 240.81 per second. These scenarios run at different times, so their differences can reflect shared host conditions.

\begin{table}[t]
\caption{Additional scenarios for D. $G$ is measured in requests per second. Cohort and rejection rates are percentages. Pass counts physical compliance in aligned blocks.}
\label{tab:stress}
\centering\footnotesize
\setlength{\tabcolsep}{3.4pt}
\begin{tabular}{@{}lrrrrr@{}}
\toprule
Scenario & $G$ & Delayed & Ordinary & Reject & Pass\\
\midrule
No delay &247.56&---&93.86&3.03&11 of 12\\
Bursts, 8\% delayed &242.22&95.06&91.56&4.97&10 of 12\\
Five workers &253.05&95.34&95.97&0.79&8 of 8\\
$400\persec$ &234.04&91.19&65.55&30.90&0 of 4\\
Earlier parsing &240.81&94.44&91.17&5.45&8 of 8\\
Two hours &251.60&96.35&95.35&1.35&887 of 900\\
\bottomrule
\end{tabular}
\end{table}

At 400 offers per second the delayed rate is still 91.19\%, but ordinary delivery falls to 65.55\% and rejection reaches 30.90\%. Protecting one cohort can transfer loss to the rest of the workload. With bounded backlog and no other errors, flow conservation requires a long-run rejection fraction of at least $\pos{1-\frac{\mu}{\lambda}}$ for arrival rate $\lambda>0$ and sustainable success rate $\mu\ge0$. Meeting the 10\% limit at 400 offers per second would require 360 successes per second. Four short blocks cannot establish a universal hardware ceiling. They do establish failure of this configuration.

\begin{figure*}[t]
\centering
\includegraphics[width=.985\textwidth]{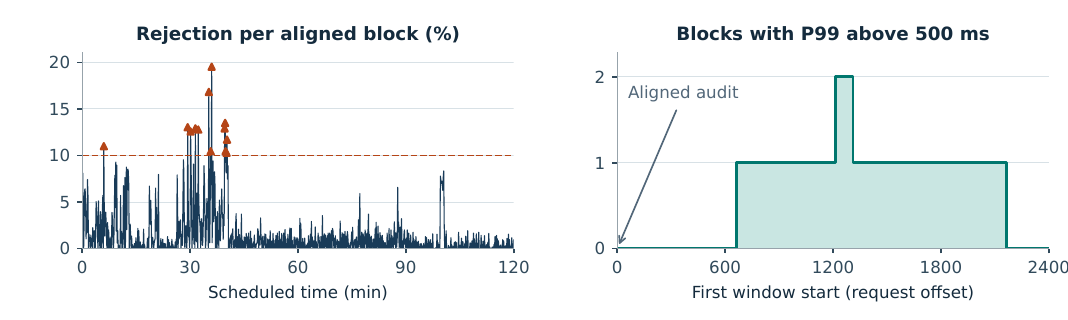}
\caption{Continuous run. Left, triangles mark the 13 aligned blocks above 10\% rejection. Right, the count of disjoint blocks violating the P99 target depends on the offset of the first complete block. The original alignment starts at offset zero and detects neither episode. The offset analysis is retrospective.}
\label{fig:duration}
\end{figure*}

\subsection{A Two-Hour Run and the Phase of Monitoring}
Over 2,160,000 scheduled offers, D makes 1,811,488 timely complete deliveries. The pooled P99 is 315.72 ms and the rejection rate is 1.35\%. There are 155 late successes and no errors other than 429 responses. All 900 aligned blocks pass the tail requirement. Thirteen exceed the rejection allowance. Across 2,157,601 sliding windows, 1,598 fail the tail requirement, 39,389 exceed the rejection allowance and 97.27\% pass the joint audit. The minimum delayed delivery rate is 82.05\%.

For a trace of $N_{\mathrm{tr}}\ge W$ offers, let $\mathcal{F}_W\subseteq\{0,\ldots,N_{\mathrm{tr}}-W\}$ index all violating windows by start. Monitoring at phase $\phi\in\{0,\ldots,W-1\}$ inspects disjoint windows starting at $\phi+jW\le N_{\mathrm{tr}}-W$ for integers $j\ge0$. The phases detecting at least one violation form the set
\begin{equation}
 \Phi_W=\{i\bmod W\mid i\in\mathcal{F}_W\}. \label{eq:phase}
\end{equation}
Each start has a unique quotient and remainder on division by $W$. Hence $\frac{|\Phi_W|}{W}$ is the fraction of detecting phases. Multiple violations can share a single phase.

The 1,598 tail failures form only two runs of starts, 216,664--218,163 and 642,013--642,110 inclusive. The second run's residues fall entirely inside the first run's residues. Thus 1,500 of 2,400 offsets (62.5\%) reveal a violation, but the original offset reveals none (Fig.~\ref{fig:duration}). This is a property of the recorded trace. It is neither a frequency of independent incidents nor an estimate of the probability of failure on a future run.

\section{Discussion and Limitations}\label{sec:discussion}
\subsection{Choosing a Service Policy}
The results suggest a practical sequence for evaluating a retrieval optimization. First fix the candidate order and ranking tier and check the output contract. Next enable the optimization with the live controller and account for every positive offer. Finally, examine the allocation of gains by cohort and by window. This sequence distinguishes exact computation savings from changes in what the service elects to compute. In both controlled pruning comparisons the dominant change was fewer unserved positives. Judging the intervention by served completeness alone would miss most of that gain.

The choice among admission policies depends on which losses an operator can tolerate. F has better aggregate throughput and rejection in the primary trial, while D has better delayed coverage in the worst observed rolling window. J is a particularly important control. It retains adaptive capacity and deadline order, achieves strong results in the follow-up and removes the urgent-group rules. These data justify testing pooled EDF before deploying the added complexity. A prospective comparison across independent service instances could determine when clustered upstream delays make the extra rules worthwhile.

\subsection{Threats to Validity}
\emph{Labels and generalization.} The workload is a reused collection of historical automotive questions. Frozen predictors and earlier design choices may reflect familiarity with it. Inherited reference sets may omit acceptable alternatives or require redundant evidence. We have no independent reannotation study for this analysis. The injected delay is a timing perturbation, and membership carries no demographic interpretation. Neither a new burst pattern nor another permutation supplies independent customers.

\emph{Deployment boundary.} Cached embeddings remove a source of tail variability. Loopback traffic, trusted timestamps, fixed read-only indexes, a single host and the absence of generation restrict the system claim. In production, a client-supplied time may be inaccurate or strategic. A gateway should validate remaining budgets and bound any priority derived from them. Workload shifts, cold embeddings, remote vector reads and retries can all change the residual distribution. None of the observed tail rates is a universal bound on those effects.

\emph{Inference and attribution.} The additional diagnostic analyses on requirement count, local quality and window phase use data already seen. The follow-up has a separate design but reuses questions and hardware. Queue carryover couples successive observations. The non-significant results cannot establish equivalence, and the single two-hour run provides no between-run estimate of long-horizon variation. The controls inspired by Envoy and SAGE implement selected ideas. A production-system comparison would require their full implementations and separately validated configurations.

\section{Conclusion}\label{sec:end}
Two distinct decisions determine timely evidence delivery. The ranker can avoid work whose result cannot affect a required prefix. The scheduler determines which clients receive the saved capacity. Under fixed inputs our two filters preserve ordered evidence, and under two live controllers they increase goodput by about eight complete deliveries per second. Aggregate latency, rejection and quality targets still permit complete loss of service to a small cohort. The sharp count bounds quantify that gap, and the receipt audit distinguishes incomplete telemetry from an actual violation. Deadline-aware scheduling substantially improves delivery over a scalar age gate on the induced-delay workload. Simpler EDF policies remain competitive. Service evaluations should report the fates of offered questions and the alignment of their audit windows alongside successful-response quality.

\section*{Data and Code Availability}
The accompanying research package contains aggregate block results, an analysis script, vector figure sources and the supplementary protocol. Customer text, reference passages, private model assets and raw request logs are excluded. The aggregates support numerical checks of the reported contrasts. Repeating the live service trials requires access to the underlying collection and service environment.

\section*{Declaration of generative AI and AI-assisted technologies in the manuscript preparation process}

During the preparation of this manuscript, the authors used AI-assisted tools for language polishing, narrative restructuring and \LaTeX{} formatting. The authors reviewed and edited the content as necessary and take full responsibility for the final manuscript.

\section*{Acknowledgments}
This work was supported in part by the National Natural Science Foundation of China under Grant No.62472058 and No.62572085, the Natural Science Foundation of Shandong Province under Grant No.ZR2024LZH013, and the State KeyLab of Processors in Institute of Computing Technology under CAS Grant No.CLQ202510.

\clearpage


\section*{Supplementary material}

# Rank-Preserving Pruning and the Limits of Aggregate SLOs in Deadline-Constrained Multi-Evidence Retrieval

*Supplementary protocol and numerical audit*

## S1 Experimental sequence and exposure

The pruning trial used 20 rounds with ten strategies and 2,400 scheduled requests per strategy per round. The delay diagnostic used eight rounds. Neither phase contributes to the following counts. The service evaluation comprises seven locally prespecified scenarios plus a follow-up planned after the primary results. These counts exclude two development runs of 4,800 offers each and all warm-up. Each row uses a new service instance. Within a row, histories persist across rounds.

| Scenario | File key | Policies | Processes | Offers ($s^{-1}$) | Rounds | Requests |
| --- | --- | --- | ---: | ---: | ---: | ---: |
| Primary | `lag` | D A R B C E F S | 4 | 300 | 16 | 307,200 |
| No delay | `normal` | D B R E S F | 4 | 300 | 12 | 172,800 |
| Burst mixture | `shift` | D H E F R B | 4 | 300 | 12 | 172,800 |
| Fifth worker | `spare` | D R B E | 5 | 300 | 8 | 76,800 |
| Overload | `over` | D R B E | 4 | 400 | 4 | 38,400 |
| Earlier parser | `compat` | D R B E | 4 | 300 | 8 | 76,800 |
| Continuous | `endure` | D | 4 | 300 | 900 | 2,160,000 |
| Follow-up | `mechanism` | D F K J | 4 | 300 | 16 | 153,600 |

### Order and timing

The policy list gives the input to balanced rotations. For eight arms the initial index order is $(0, 1, 7, 2, 6, 3, 5, 4)$. Each round adds its zero-based round index modulo the number of policies, reversing the base order on the second square. The follow-up uses a separate pseudorandom permutation at the start of each four-round square, seeded with 1,034,817. Each round uses two shuffles of the 1,200 questions. The trace generator seeds Python's pseudorandom generator with $3{,}447{,}199 + 10{,}000k + j$ for one-based round $j$, with scenario indices $k = 2, \ldots, 9$ in the order above.

Index offers from $i = 0$. The main rule adds 235 ms when $(i - 3j) \bmod 25 = 11$. The burst mixture instead delays two neighboring positions where $(i - 7j) \bmod 25 \in \{1, 2\}$. The wait is selected from $(160, 240, 300)$ ms by index $(\lfloor \frac{i}{25} \rfloor + j) \bmod 3$. Interarrival gaps in that scenario are independent gamma draws with shape 2 and scale 0.5, multiplied by alternating 0.68 and 1.32 factors in groups of 60, then normalized to unit sample mean within a pass. The other scenarios use regular planned gaps. The overload block lasts six seconds. Other blocks last eight seconds.

### Service boundary

The client uses 210 HTTP clients with one connection each and a 30 s transport timeout. The 500 ms objective is scored independently. Standard service trials use `httptools` 0.7.1 and `orjson` 3.11.5. The compatibility trial restores the preceding HTTP and Qdrant decoding path. No measured service scenario recorded an embedding call, a vector-store retry, a vector read interruption or an exhausted retry. The experiments therefore provide no stress evidence about recovery from those failures.

# S2 Controller and ranking details

## Capacity estimates for the insertion controller

With $w$ workers, initialize the rate $\widehat{\mu}$ at $64w$ completions per second. Keep the last 80 successful finish times. Let $m_f$ be their count and $\Delta_f$ their span in seconds. Update only if $m_f \geq 32$ and the completed job had admission depth $z = n + 1 \geq \max\{4, 0.035\,\widehat{\mu}\}$, where 0.035 is in seconds. Then

$$
\begin{aligned}
\widetilde{\mu} &= \frac{m_f - 1}{\max\{\Delta_f, 10^{-6}\}}, \\
\widehat{\mu}_{\text{next}} &= 0.964\,\widehat{\mu} + 0.036\ \text{clip}_{[0.6\widehat{\mu}, 1.5\widehat{\mu}]}(\widetilde{\mu}).
\end{aligned}
\tag{S1}
$$

After an inter-offer gap longer than 1.5 s for this controller, the finish-time buffer is cleared. The rate estimate persists. Each pending record stores its policy sequence number, original position in the urgency class, admission age, forecast $(n + 1)\delta$ and deadline. Unacknowledged metadata are bounded to 4,800 entries. A later receipt for an evicted identifier has no effect. Aggregate client metrics are always computed using the load generator's own response log.

The ordinary residual buffer holds 320 observations. Initialize $J = 55$ ms. When a receipt for an ordinary request arrives at a multiple of 16 acknowledgments and at least 48 residuals exist, take their nearest-rank P99, clip to $[0.06D, 0.32D]$ and smooth with gain 0.2. The urgent fraction starts at 0.04. The two loss histories are indexed by their own cohort counters, while the overall rejection and permit counts use all decisions. An expired loss cannot retroactively change a closed window. The mean reserve in the main article uses successful responses, for which control metadata are available.

## Controls and the depth decision

The remaining-time gate estimates elapsed budget as age plus forecast work and a residual margin. It maintains a normalized residual P99.5 over at most 320 receipts, clipped to $[0.02, 0.55]$ and smoothed with gain 0.34. Its additional cushion is $0.13 - 0.09\,p_{\text{rej}}^2$ with the gate's own rejection pressure $p_{\text{rej}}$. The total normalized margin is the larger of 0.14 and the smoothed quantile plus cushion, plus a decaying late-response penalty. The gate rejects when the normalized work estimate exceeds one or at the hard cap. A rolling forecast guard has 13 conditional permits per 2,400 offers. The age-blind control uses server timing and a rolling guard without the client-age term.

The gradient adaptation estimates a baseline median from 50 successes and refreshes it after 60 active seconds. At intervals of at least 100 ms, it multiplies the old cap by the baseline-to-recent median ratio scaled by 1.5 and clipped to $[0.5, 2]$, adds the square root of this product and clips the integer limit to $[32, 128]$. This is an application-level controller. The depth adaptation uses a learned binary choice in spare capacity under the remaining-time gate. It is inspired by SLO-aware retrieval depth selection. It does not reproduce the entire SAGE framework.

In A–D the deep tier requires a valid probe, no exception, depth $z = n + 1 < 25$ and predicted work below $0.14D$. Otherwise the tier is light. For eligible requests a frozen predictor returns gains $g_1, g_2$ and a cost $c_{\text{ms}}$ clipped to $[2, 45]$ in milliseconds. Choose deep exactly when the following test passes, using a 10 ms cost scale.

$$
\begin{aligned}
\omega(z) &= -0.015 + 0.05\ \text{clip}_{[0,1]}\left(\frac{z - 7}{17}\right), \\
0.35g_1 + 0.65g_2 &\geq \omega(z)\,\frac{c_{\text{ms}}}{10}.
\end{aligned}
\tag{S2}
$$

The light-only reference disables both filters and stores a 96-bit digest of the ordered paragraph IDs. Matching digests on comparable requests provide an empirical check separate from the conditional proof.

## Mapping policy identifiers

A and B use the same scalar gate. C and D use the insertion controller in Fig. 3 of the article. A and C disable both pruning operations. F and K share a fixed limit of 64. H and J use the ordinary dynamic capacity $C$ without class reservation or the urgent check. The waiting order is EDF in C, D, F and J, and FIFO in the remaining policies. A fixed limit or an adaptive limit may therefore be compared at a common waiting order.

# S3 Primary and follow-up contrasts

For goodput $G$, effects are in timely complete requests per second. For delayed delivery $U_A$, effects are percentage points. Differences use the first policy minus the second. The interaction equals $\Delta_{\text{int}} = (Y_{\text{D}} - Y_{\text{C}}) - (Y_{\text{B}} - Y_{\text{A}})$ for round outcomes $Y_a$ under policies $a$. Each round has equal weight. Ahead counts differences above $10^{-10}$ in the original units. Intervals are individual paired percentile intervals over 10,000 round resamples. The final column repeats the exact test and Holm correction after averaging adjacent rounds in pairs.

| Metric | Contrast | Effect | 95% interval | Ahead | Raw $p$ | Holm $p$ | Paired-2 $p_{\text{adj}}$ |
|---|---|---:|---:|---:|---:|---:|---:|
| **Primary** 20 tests, 16 paired rounds | | | | | | | |
| $G$ | D–A | +14.29 | [+6.49, +24.28] | 14 of 16 | 0.00122 | 0.01343 | 0.20312 |
| $G$ | D–B | +8.12 | [+0.62, +17.18] | 12 of 16 | 0.06326 | 0.37958 | 0.42969 |
| $G$ | D–C | +8.53 | [+3.51, +14.74] | 14 of 16 | 0.00256 | 0.02563 | 0.23438 |
| $G$ | D–E | +5.15 | [+1.13, +9.09] | 13 of 16 | 0.02878 | 0.20145 | 0.23438 |
| $G$ | D–F | −2.23 | [−4.88, +0.29] | 5 of 16 | 0.12622 | 0.63110 | 0.32812 |
| $G$ | D–R | +1.78 | [−3.24, +7.50] | 11 of 16 | 0.57755 | 1.00000 | 1.00000 |
| $G$ | D–S | +5.07 | [+1.36, +8.38] | 12 of 16 | 0.01752 | 0.14941 | 0.32812 |
| $G$ | B–A | +6.16 | [−4.62, +16.47] | 13 of 16 | 0.32196 | 1.00000 | 0.84375 |
| $G$ | C–A | +5.76 | [−3.81, +16.48] | 12 of 16 | 0.33447 | 1.00000 | 0.84375 |
| $G$ | Interaction | +2.37 | [−9.65, +15.13] | 6 of 16 | 0.72913 | 1.00000 | 1.00000 |
| $U_A$ | D–A | +87.04 | [+83.34, +90.25] | 16 of 16 | 0.00003 | 0.00061 | 0.15625 |
| $U_A$ | D–B | +58.00 | [+48.58, +68.08] | 16 of 16 | 0.00003 | 0.00061 | 0.15625 |
| $U_A$ | D–C | +2.52 | [+1.16, +4.43] | 13 of 16 | 0.00085 | 0.01025 | 0.15625 |
| $U_A$ | D–E | +6.13 | [+4.12, +8.28] | 14 of 16 | 0.00012 | 0.00183 | 0.15625 |
| $U_A$ | D–F | +1.86 | [+0.46, +3.69] | 9 of 16 | 0.01660 | 0.14941 | 0.23438 |
| $U_A$ | D–R | +7.94 | [+4.44, +12.86] | 15 of 16 | 0.00006 | 0.00098 | 0.15625 |
| $U_A$ | D–S | +73.63 | [+67.86, +79.27] | 16 of 16 | 0.00003 | 0.00061 | 0.15625 |
| $U_A$ | B–A | +29.03 | [+19.80, +37.80] | 14 of 16 | 0.00012 | 0.00183 | 0.20312 |
| $U_A$ | C–A | +84.51 | [+80.41, +88.28] | 16 of 16 | 0.00003 | 0.00061 | 0.15625 |
| $U_A$ | Interaction | −26.51 | [−35.37, −17.16] | 1 of 16 | 0.00027 | 0.00357 | 0.20312 |
| **Follow-up** 6 tests, 16 paired rounds | | | | | | | |
| $G$ | F–K | −0.72 | [−4.20, +2.44] | 7 of 16 | 0.69977 | 1.00000 | 1.00000 |
| $G$ | D–J | −1.14 | [−3.03, +0.66] | 6 of 16 | 0.26050 | 1.00000 | 1.00000 |
| $G$ | D–F | +1.35 | [−2.07, +6.17] | 8 of 16 | 0.76379 | 1.00000 | 1.00000 |
| $U_A$ | F–K | +2.95 | [+0.06, +5.95] | 9 of 16 | 0.07959 | 0.47754 | 0.56250 |
| $U_A$ | D–J | +0.51 | [−0.29, +1.34] | 6 of 16 | 0.28906 | 1.00000 | 1.00000 |
| $U_A$ | D–F | +1.95 | [−0.20, +5.38] | 6 of 16 | 0.21875 | 1.00000 | 1.00000 |

## Testing assumptions and interpretation

Let $x_j$ be the paired differences for $n_b$ rounds or adjacent-round pairs. Use fractions for $U_A$ before conversion to points. The two-sided test includes numerical ties with $\epsilon_{\text{num}} = 10^{-8}$ for the pruning trial and $10^{-10}$ for the service evaluation.

$$p_{\text{flip}} = 2^{-n_b} \sum_{\boldsymbol{\varepsilon} \in \{-1,1\}^{n_b}} \mathbf{1}\left\{ \left| \sum_{j=1}^{n_b} \varepsilon_j x_j \right| \geq \left| \sum_{j=1}^{n_b} x_j \right| - \epsilon_{\text{num}} \right\}. \tag{S3}$$

Within each family of $m_h$ tests, order the raw values $p_{(1)} \leq \cdots \leq p_{(m_h)}$. Holm adjustment gives

$$p_{(j)}^{\text{Holm}} = \min\left\{ 1, \max_{1 \leq i \leq j} \left[ (m_h - i + 1)\, p_{(i)} \right] \right\}, \qquad j = 1, \ldots, m_h. \tag{S4}$$

The primary and follow-up families were defined separately. The individual intervals do not control familywise error.

Paired bootstrap seeds are 25,122 for the pruning trial and 34,971 for the service evaluation (NumPy default generator per contrast). The null assumes joint invariance to independent sign flips. Pairing adjacent rounds leaves eight units per family above. D and J passed all follow-up joint windows. This descriptive finding does not establish equivalence.

# S4 Additional load scenarios

All contrasts below are exploratory. Each scenario has its own Holm family. The no-delay scenario has no delayed cohort. Units, uncertainty intervals and the paired-round sensitivity analysis follow Section S3. Values are rounded only for display.

| Metric | Contrast | Effect | 95% interval | Ahead | Raw $p$ | Holm $p$ | Paired-2 $p_{\text{adj}}$ |
| --- | --- | --- | --- | --- | --- | --- | --- |
| **No delay** 5 tests, 12 paired rounds | | | | | | | |
| $G$ | D–B | −1.43 | [−6.09, +1.43] | 7 of 12 | 0.90674 | 1.00000 | 1.00000 |
| $G$ | D–E | −0.19 | [−4.17, +3.68] | 5 of 12 | 0.93652 | 1.00000 | 1.00000 |
| $G$ | D–F | −2.89 | [−10.02, +2.03] | 4 of 12 | 0.54932 | 1.00000 | 1.00000 |
| $G$ | D–R | −3.66 | [−10.46, +0.82] | 4 of 12 | 0.29980 | 1.00000 | 1.00000 |
| $G$ | D–S | +39.12 | [+0.35, +89.92] | 9 of 12 | 0.11719 | 0.58594 | 1.00000 |
| **Bursts** 10 tests, 12 paired rounds | | | | | | | |
| $G$ | D–B | +7.68 | [+3.79, +11.47] | 9 of 12 | 0.00537 | 0.03223 | 0.31250 |
| $G$ | D–E | +10.96 | [+0.72, +21.94] | 7 of 12 | 0.07861 | 0.31445 | 0.46875 |
| $G$ | D–F | −1.96 | [−8.58, +4.49] | 5 of 12 | 0.58594 | 0.91846 | 0.68750 |
| $G$ | D–H | +4.83 | [−4.69, +14.19] | 7 of 12 | 0.34912 | 0.91846 | 0.68750 |
| $G$ | D–R | +3.67 | [−3.06, +9.88] | 7 of 12 | 0.30615 | 0.91846 | 0.65625 |
| $U_A$ | D–B | +70.42 | [+67.66, +73.23] | 12 of 12 | 0.00049 | 0.00488 | 0.31250 |
| $U_A$ | D–E | +13.17 | [+7.50, +19.42] | 10 of 12 | 0.00195 | 0.01367 | 0.31250 |
| $U_A$ | D–F | +2.03 | [+0.16, +3.78] | 9 of 12 | 0.06055 | 0.30273 | 0.50000 |
| $U_A$ | D–H | +18.01 | [+10.98, +25.33] | 12 of 12 | 0.00049 | 0.00488 | 0.31250 |
| $U_A$ | D–R | +13.19 | [+8.93, +17.60] | 12 of 12 | 0.00049 | 0.00488 | 0.31250 |
| **Five workers** 6 tests, 8 paired rounds | | | | | | | |
| $G$ | D–B | +6.84 | [+1.86, +11.56] | 7 of 8 | 0.03906 | 0.12500 | 0.75000 |
| $G$ | D–E | +4.42 | [+2.28, +6.36] | 7 of 8 | 0.01562 | 0.07812 | 0.75000 |
| $G$ | D–R | +2.42 | [−1.70, +6.12] | 5 of 8 | 0.28906 | 0.28906 | 0.75000 |
| $U_A$ | D–B | +56.77 | [+45.32, +68.43] | 8 of 8 | 0.00781 | 0.04688 | 0.75000 |
| $U_A$ | D–E | +3.59 | [+1.35, +5.47] | 6 of 8 | 0.03125 | 0.12500 | 0.75000 |
| $U_A$ | D–R | +2.62 | [+0.98, +4.11] | 6 of 8 | 0.04688 | 0.12500 | 0.75000 |
| **Overload** 6 tests, 4 paired rounds | | | | | | | |
| $G$ | D–B | +97.83 | [+0.00, +195.67] | 3 of 4 | 0.37500 | 1.00000 | 1.00000 |
| $G$ | D–E | −1.50 | [−6.75, +3.75] | 2 of 4 | 0.75000 | 1.00000 | 1.00000 |
| $G$ | D–R | −2.08 | [−7.42, +4.29] | 1 of 4 | 0.62500 | 1.00000 | 1.00000 |
| $U_A$ | D–B | +91.04 | [+86.53, +93.81] | 4 of 4 | 0.12500 | 0.75000 | 1.00000 |
| $U_A$ | D–E | +32.96 | [+28.02, +37.11] | 4 of 4 | 0.12500 | 0.75000 | 1.00000 |
| $U_A$ | D–R | +50.90 | [+47.26, +56.03] | 4 of 4 | 0.12500 | 0.75000 | 1.00000 |
| **Earlier parser** 6 tests, 8 paired rounds | | | | | | | |
| $G$ | D–B | +3.48 | [−0.84, +7.05] | 6 of 8 | 0.16406 | 0.32812 | 0.75000 |
| $G$ | D–E | +6.22 | [−1.34, +13.81] | 5 of 8 | 0.17969 | 0.32812 | 0.75000 |
| $G$ | D–R | +9.88 | [+3.91, +16.05] | 6 of 8 | 0.03125 | 0.12500 | 0.75000 |
| $U_A$ | D–B | +86.37 | [+82.87, +89.92] | 8 of 8 | 0.00781 | 0.04688 | 0.75000 |
| $U_A$ | D–E | +6.73 | [+2.84, +10.89] | 6 of 8 | 0.03125 | 0.12500 | 0.75000 |
| $U_A$ | D–R | +21.29 | [+12.27, +30.84] | 8 of 8 | 0.00781 | 0.04688 | 0.75000 |

## Stress interpretation

All four policies in the 400 requests per second comparison face capacity pressure. A large positive delayed contrast can coexist with a substantial decline for ordinary requests. The main article therefore reports rates for both cohorts and rejection on the full offered population. With just four rounds, the minimum attainable two-sided sign-flip value is 0.125 before any adjustment. An absence of small values in that scenario is uninformative about equivalence.

# S5 Earlier trial and audit trail

## Initial pruning trial

The pruning trial estimate subtracts the named comparator from the filtered service. Goodput is in complete requests per second. This earlier family contains nine paired comparisons on 20 rounds. The fourth row is the controlled two-switch ablation used in the manuscript. The other rows put the result in context. A shared-filter control with a different controller or tier rule need not be slower.

| Comparator | Effect | 95% interval | Raw $p$ | Holm $p$ |
| --- | ---: | ---: | ---: | ---: |
| Earlier controller | +6.28 | [+3.47, +8.76] | 0.00064 | 0.00449 |
| Rolling predecessor | +2.08 | [−2.62, +6.68] | 0.40759 | 1.00000 |
| Quality-prioritized predecessor | +6.81 | [+3.21, +9.99] | 0.00197 | 0.00984 |
| Identical controller, unpruned | +8.25 | [+4.06, +11.97] | 0.00106 | 0.00634 |
| Shared filters, gradient | −0.11 | [−3.05, +2.73] | 0.94424 | 1.00000 |
| Shared filters, depth policy | −0.95 | [−3.48, +1.66] | 0.48209 | 1.00000 |
| Fixed admission margin | −1.68 | [−4.30, +0.73] | 0.21984 | 0.87935 |
| Earlier depth policy | +7.41 | [+4.39, +10.32] | 0.00022 | 0.00174 |
| Earlier gradient | +14.13 | [+9.42, +19.40] | $< 0.00001$ | 0.00003 |

## Motivating replay and evidence ceilings

In the eight blocks of the delay diagnostic, the scalar gate delivers 63 of 664 delayed positives. The age-blind gate delivers 552 and the gradient control 609. Positions and the common decoding path change in the primary comparison. Within-study differences are the relevant estimates. For the primary trace the number of answerable questions by disjoint requirement count is as follows.

| Groups | 1 | 2 | 3 | 4 | 5 | 6 | 7 | 8 | 9 | 10 | 11 | 12 | 15 | 59 |
| --- | ---: | ---: | ---: | ---: | ---: | ---: | ---: | ---: | ---: | ---: | ---: | ---: | ---: | ---: |
| Questions | 549 | 221 | 115 | 70 | 41 | 19 | 18 | 8 | 5 | 3 | 2 | 2 | 1 | 1 |

The six questions above ten groups include one with 59. The ceiling calculation assumes one distinct original paragraph per returned position, as evaluated here. A larger evidence bundle, an extractive summary or different reference granularity would change the coverage problem and require a separate audit.

## How to reproduce the numerical checks

Run `python replication/verify.py` with assertions enabled. The script checks nine tests from the pruning trial, outcomes for the 1,316 service evaluation blocks, all 59 service contrasts and Holm adjustments, and the window phases against the recorded runs. Add `–intervals` to reproduce all 68 bootstrap intervals with NumPy. The plot script needs NumPy and Matplotlib. The table script requires Python 3.10 or later. Both read the exported aggregates.

The private preparation step checks source hashes for the primary and endurance logs that it reads, verifies disjointness of annotated groups and constructs the exported strata and offset counts. The public checks operate on aggregates. They cannot independently recover the labels, the contents of the paragraphs, the execution order within each block or the raw receipt timestamps. The data package contains no customer questions or credentials.


\end{document}